\documentclass[twocolumn,twocolappendix]{aastex701}

\usepackage{amsmath}
\usepackage{xspace}

\newcommand{\taur}{\tau_{\rm reio}}
\newcommand{\lcdm}{$\Lambda$CDM\xspace}
\newcommand{\cfc}{\texttt{21cmFirstCLASS}\xspace}
\newcommand{\xhi}{\bar{x}_{\text{H\,\textsc{i}}}}

\DeclareRobustCommand{\nosp}{\ifhmode\unskip\fi}

\shorttitle{21 cm Signatures of Mass-varying Dark Matter}
\shortauthors{Pal \& Duary}

\begin{document}

\title{21 cm Signatures of Mass-varying Dark Matter}

\author[gname=Sourav,sname=Pal]{Sourav Pal}
\affiliation{Physics and Applied Mathematics Unit, Indian Statistical Institute, Kolkata 700108, India}
\email[show]{soupal1729@gmail.com}
\correspondingauthor{Sourav Pal}

\author[gname=Tanima,sname=Duary]{Tanima Duary}
\affiliation{Physics and Applied Mathematics Unit, Indian Statistical Institute, Kolkata 700108, India}
\email[show]{duarytanima@gmail.com}

\begin{abstract}
In mass-varying dark matter (MVDM) the dark matter particle is massless at early times and acquires its present-day mass $M$ around a transition redshift $z_t$. Perturbations that enter the horizon before the transition are erased by free streaming, which suppresses the formation of the low-mass halos that host the first galaxies. We present the first study of MVDM with the 21~cm signal from cosmic dawn and reionization, using semi-numerical simulations that include both Population~II stars in atomic-cooling halos and Population~III stars in molecular-cooling minihalos, with Lyman--Werner and streaming-velocity feedback, for $30\leq M\leq10^4$\,eV and $10^5\leq z_t\leq10^7$. Models with $M\lesssim100$\,eV almost entirely erase the absorption trough of the global signal, a late transition ($z_t=10^5$) delays it to $z\approx8$--$9$, and for $z_t\gtrsim10^6$ and $M\gtrsim10^3$\,eV it is nearly twice as deep as in \lcdm. All models differ significantly from \lcdm in the 21~cm power spectrum measurable by HERA. The optical depth to reionization excludes $M\lesssim100$\,eV at more than $2\sigma$ for all $z_t$, which is confirmed by the late end of reionization in these models. A Fisher analysis shows that degeneracies with the stellar astrophysics, rather than instrumental sensitivity, limit the HERA constraints on $M$ and $z_t$.
\end{abstract}




\section{Introduction}
\label{sec:intro}
Although cold dark matter (CDM) successfully describes the large-scale structure of the Universe, the particle nature of dark matter remains unknown, and many extensions of the CDM paradigm leave their clearest imprint on small scales. One such extension is mass-varying dark matter
(MVDM), in which the mass of the dark matter particle evolves with cosmic time
\citep{Casas:1991ky,Anderson:1997un,Fardon:2003eh,Chitov:2009ph,Bernardini:2009bn,Bjaelde:2010vt,Davoudiasl:2019xeb,Mandal:2022yym,Delaunay:2026pnu}. In the phenomenological model of \citet{Das:2023enn}, the particle is massless at early times and acquires a mass $M$ around a transition redshift $z_t$. Before the transition it behaves as radiation and free-streams out of all perturbations within the horizon, leading to a cut-off in the matter power spectrum. In contrast to thermal warm dark matter (WDM), whose cut-off is determined by the particle mass alone and is constrained by the Ly$\alpha$ forest \citep{Viel:2005qj,Viel:2013fqw,Irsic:2017ixq}, the cut-off in MVDM depends on both $M$ and $z_t$. Current CMB and weak-lensing data require $\log_{10}z_t\gtrsim4.5$--$5.2$ and $M\gtrsim20$--$50$\,eV, depending on the data combination \citep{Chakraborty:2024pxy}.

The 21~cm line of neutral hydrogen traces the thermal and ionization state of the intergalactic medium (IGM) during cosmic dawn and the epoch of reionization \citep{Bharadwaj:2000av,Pritchard:2008da,Furlanetto:2009qk,Liu:2012xy,Munoz:2020itp,Furlanetto:2006jb,PritchardLoeb:2012}. It is targeted by global-signal experiments such as EDGES \citep{Bowman:2018yin} and SARAS~3 \citep{Singh:2021mxo}, and by interferometers such as the Hydrogen Epoch of Reionization Array (HERA) \citep{DeBoer:2016tnn}, which has already placed upper limits on the 21~cm power spectrum \citep{HERA:2021noe,HERA:2021bsv,HERA:2022wmy}. Since the first galaxies form in rare, low-mass halos, the 21~cm signal is particularly sensitive to a suppression of small-scale power, as shown for WDM \citep{Sitwell:2013fpa,Safarzadeh:2018hhg,Schneider:2018xba,Boyarsky:2019fgp}, fuzzy dark matter \citep{Lidz:2018fqo,Jones:2021mrs,Hotinli:2021vxg,Flitter:2022pzf}, and more general modifications of the small-scale power spectrum \citep{Munoz:2019hjh}. The signal also responds to dark matter microphysics through the thermal state of the gas, as studied for dark matter--baryon scattering \citep{Tashiro:2014tsa,Munoz:2015bca,Barkana:2018lgd,Munoz:2018pzp,Fialkov:2018xre}, annihilation and decay \citep{Evoli:2014pva,Lopez-Honorez:2016sur,DAmico:2018sxd,Liu:2018uzy,Facchinetti:2023slb,Sun:2023acy}, and, in the dark ages, the co-SIMP model \citep{Smirnov:2020zwf} by \citet{Paul:2025fwa}. After reionization, 21~cm intensity mapping can probe WDM \citep{Carucci:2015bra} and ultra-light axions \citep{Bauer:2020zsj,Paul:2026cbt}. Two stellar populations are expected to contribute during this epoch: Population~II (Pop~II) stars in galaxies hosted by atomic-cooling halos, and Population~III (Pop~III) stars in minihalos below the atomic-cooling threshold ($\sim10^{8}\,M_\odot$), which cool through molecular hydrogen \citep{Tegmark:1996yt,Barkana:2000fd,Bromm:2013iya}. Star formation in minihalos is regulated by Lyman--Werner (LW) radiation \citep{Haiman:1996rc,Machacek:2000us} and by the relative velocity between dark matter and baryons \citep{Tseliakhovich:2010bj,Fialkov:2011iw}, both of which leave characteristic imprints on the 21~cm signal \citep{Visbal:2012aw,Fialkov:2012su,Qin:2020xyh,Magg:2021jyc,Gessey-Jones:2022njt}. The model of \citet{Munoz:2021psm}, hereafter EOS2021, includes both populations and these feedback processes, and has been adopted as the fiducial astrophysics in 21~cm forecasts for extended cosmologies \citep[e.g.,][]{Adi:2024ebl}.

The 21~cm signatures of MVDM have not been studied so far. In this paper we present the first such study, modeling the contributions of both Pop~II and Pop~III stars self-consistently within the EOS2021 framework. Because the MVDM cut-off affects the abundance of both atomic- and molecular-cooling halos, the two populations respond differently to the transition, and their combined effect determines the timing of cosmic dawn and reionization. We examine the global signal, the 21~cm power spectrum and its detectability with HERA, the optical depth to reionization and the ionization history, and we quantify how degeneracies with the astrophysical parameters of both stellar populations affect the constraints on MVDM.
\section{Mass-varying Dark Matter}
\label{sec:mvdm}
\begin{figure*}[ht!]
    \centering
    \includegraphics[width=0.85\textwidth]{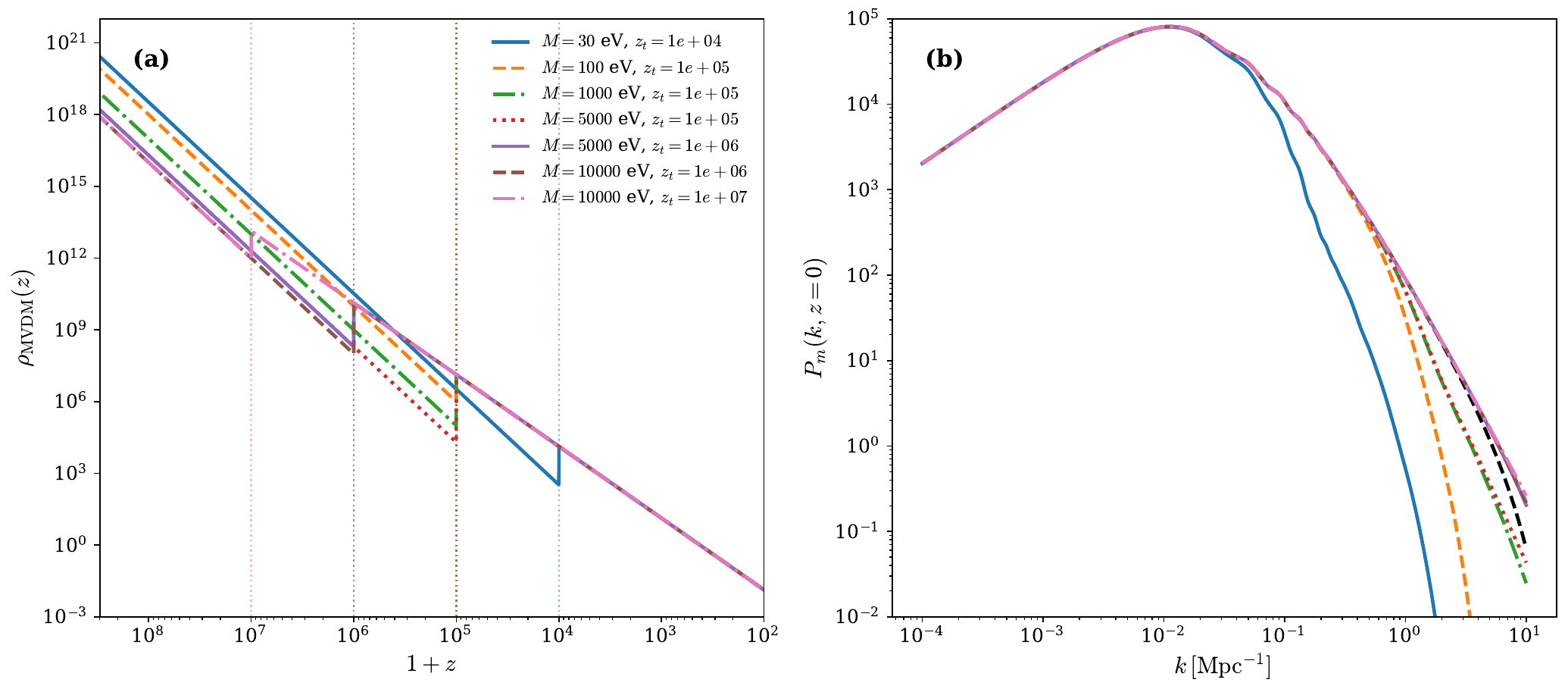}
    \caption{Background evolution and matter power spectrum in MVDM. (a) Background energy density of MVDM as a function of
    $1+z$ for representative values of $(M,z_t)$, computed from
    Equation~(\ref{eq:rho_mvdm}). The vertical dotted lines mark the
    transition redshifts. (b) Linear matter power spectra at $z=0$ for
    the same models, compared with \lcdm (black dashed line).}
    \label{fig:rho_pk}
\end{figure*}

Following \citet{Das:2023enn} and \citet{Chakraborty:2024pxy}, we model MVDM as a fermionic thermal relic with comoving temperature $T$, without specifying the particle-physics mechanism responsible for the mass
generation. The mass evolves as
\begin{equation}
    m(z) = \frac{M}{2}\left[1 - \tanh\left(\frac{z - z_t}{\Delta z}\right)\right],
    \label{eq:mz}
\end{equation}
where $\Delta z$ sets the duration of the transition. We restrict ourselves to the fast-transition regime, $\Delta z=1\ll z_t$, in which the species is relativistic until $z_t$ and non-relativistic immediately afterwards, i.e., $M\gg T_t$, where $T_t$ is the MVDM temperature at the transition. For a Fermi--Dirac distribution $f(q/T)$ of the comoving momentum $q$, the background energy density is
\begin{equation}
\begin{split}
    \rho_{\rm MVDM}(z) &= a^{-4}\int {\rm d}q\, {\rm d}\Omega\, q^2\, f(q/T)\, \epsilon(q,z),\\
    \epsilon(q,z) &= \sqrt{q^2 + a^2 m^2(z)},
\end{split}
    \label{eq:rho_mvdm}
\end{equation}
with $a=(1+z)^{-1}$. The density therefore scales as $(1+z)^4$ before the transition and as $(1+z)^3$ after it. Once its present-day value is fixed to the observed dark matter abundance, the density increases at the transition by a factor of order the ratio of the final rest-mass energy to the mean momentum,
\begin{equation}
    \frac{\rho_{\rm MVDM}(z_t^-)}{\rho_{\rm MVDM}(z_t^+)} \sim \frac{M}{T_t},
    \label{eq:jump}
\end{equation}
where $z_t^{+}$ and $z_t^{-}$ refer to epochs immediately before and after the transition (Figure~\ref{fig:rho_pk}(a)). Prior to the transition MVDM contributes to the effective number of relativistic species by
\citep{Das:2023enn}
\begin{equation}
    \Delta N_{\rm eff} \approx \frac{\rho_{\rm MVDM}(z=0)}{\rho_{\nu}^{\rm th}(z=0)}\,\frac{T_t}{M}\,\frac{1}{1+z_t},
    \label{eq:dneff}
\end{equation}
where $\rho_\nu^{\rm th}$ is the energy density of a single thermal neutrino species. For $z_t\gtrsim10^5$ and $M\gg T_t$ this gives $\Delta N_{\rm eff}\lesssim10^{-2}$, well within current bounds, so that the effects discussed below arise from the growth of structure rather than from the expansion history.

The evolution of the MVDM phase-space perturbation $\Psi$ is described by the collisionless Boltzmann hierarchy \citep{MaBertschinger:1995ni},
\begin{align}
    \dot\Psi_0 &= -\frac{qk}{\epsilon}\Psi_1 - \dot\phi\,\frac{{\rm d}\ln f_0}{{\rm d}\ln q}, \nonumber\\
    \dot\Psi_1 &= \frac{qk}{3\epsilon}\left(\Psi_0 - 2\Psi_2\right) - \frac{\epsilon k}{3q}\,\psi\,\frac{{\rm d}\ln f_0}{{\rm d}\ln q}, \nonumber\\
    \dot\Psi_\ell &= \frac{qk}{(2\ell+1)\epsilon}\left[\ell\,\Psi_{\ell-1} - (\ell+1)\,\Psi_{\ell+1}\right], \qquad \ell \geq 2,
    \label{eq:boltzmann}
\end{align}
where $\Psi_\ell$ are the Legendre multipoles of $\Psi$, $\phi$ and $\psi$ are the metric potentials in the conformal Newtonian gauge, $f_0$ is the background distribution, and dots denote derivatives with respect to conformal time. Unlike the case of massive neutrinos \citep{Lesgourgues:2006nd,Lesgourgues:2013sjj} or WDM, the mass now depends explicitly on time through $\epsilon(q,z)$. If the mass were sourced by a dynamical scalar field, the momentum equation would contain an additional fifth-force term, as in mass-varying neutrino models \citep{Brookfield:2005bz,Ichiki:2007ng}; consistently with the phenomenological treatment of Equation~(\ref{eq:mz}), we neglect this term.

We solve Equations~(\ref{eq:rho_mvdm}) and~(\ref{eq:boltzmann}) with a modified version of the Boltzmann code \texttt{CLASS} \citep{Blas:2011rf,lesgourgues2011cosmic}, in which the time-dependent mass of Equation~(\ref{eq:mz}) is implemented in the background and perturbation equations of the non-cold relic sector \citep{lesgourgues2011cosmic}. For each value of $M$, the number of internal degrees of freedom of the MVDM species is chosen such that the present-day dark matter density is $\Omega_{\rm dm}h^2=0.12$. The resulting linear matter power spectra are shown in Figure~\ref{fig:rho_pk}(b). Free streaming before $z_t$ suppresses power on scales smaller than the horizon at the transition, by the same mechanism that produces the cut-off in WDM \citep{Bode:2000gq,Viel:2005qj} and massive-neutrino cosmologies \citep{Hu:1997mj,Lesgourgues:2006nd,Shoji:2010hm,Pal:2023dcs}. For fixed $M$, a later transition extends the free-streaming phase and moves the cut-off to larger scales \citep{Das:2023enn,Chakraborty:2024pxy}. The free-streaming radiation-like phase also induces a small phase shift in the baryon acoustic oscillations, analogous to that produced by neutrinos \citep{Bashinsky:2003tk,Baumann:2017lmt}. Through the halo mass function \citep{Sheth:1999mn}, the small-scale suppression reduces the abundance of the halos that host both stellar populations, and it is this effect that we probe with the 21~cm signal.

\section{Simulations of the 21~cm Signal}
\label{sec:sims}
\subsection{The 21~cm Signal}
The cosmological 21~cm signal arises from the hyperfine transition of neutral hydrogen and is conventionally expressed as a differential brightness temperature against the background radiation (taken to be the CMB),
\begin{equation}
    T_{21} = \frac{T_s - T_\gamma}{1+z}\left(1 - e^{-\tau_{21}}\right),
    \label{eq:T21}
\end{equation}
where $T_\gamma$ is the background radiation temperature, $\tau_{21}$ is the 21~cm optical depth, and $T_s$ is the spin temperature, sourced by radiative coupling to $T_\gamma$, collisional coupling to the gas kinetic temperature $T_k$, and Wouthuysen--Field coupling via Ly$\alpha$ scattering \citep{Furlanetto:2006jb, PritchardLoeb:2012, Wouthuysen:1952, 1958PIRE...46..240F}. At the perturbative level, spatial fluctuations $\delta T_{21}(\boldsymbol{x},z) \equiv T_{21}(\boldsymbol{x},z) - \bar T_{21}(z)$ are characterized via the dimensionless 21~cm power spectrum,
\begin{equation}
    \Delta_{21}^2(k,z) = \frac{k^3 P_{21}(k,z)}{2\pi^2}.
    \label{eq:delta21}
\end{equation}
\subsection{Simulation Setup}
We simulate the 21~cm signal with a modified version of the semi-numerical code \cfc \citep{Flitter:2023mjz,Flitter:2023xrn}, which is built on \texttt{21cmFAST} \citep{Mesinger:2010ne,Murray:2020trn} and evolves the density and velocity fields consistently with the linear growth computed by \texttt{CLASS} from recombination onwards. We modified the code to take as input the MVDM transfer functions described in Section~\ref{sec:mvdm}. The simulations follow a comoving volume of $(512\,{\rm Mpc})^3$ on a $128^3$ grid, corresponding to a cell size of $4$\,Mpc, and are run down to $z=6$. All simulations use the same realization of the initial conditions, so that differences between models are not affected by cosmic variance. As in other semi-numerical approaches, individual halos are not resolved: the star-formation rate density in each cell is obtained from the conditional halo mass function derived from the linear power spectrum, so that the MVDM suppression enters directly through the abundance of star-forming halos. We adopt the cosmological parameters $h=0.6736$, $\Omega_b=0.0493$, $\Omega_m=0.3153$, $A_s=2.1\times10^{-9}$ and $n_s=0.9649$ \citep{Planck:2018vyg}.

Star formation follows the EOS2021 model \citep{Munoz:2021psm}, which extends the galaxy model of \citet{Park:2018ljd} to minihalos \citep{Qin:2020xyh} and in which galaxies hosted by atomic-cooling halos form Pop~II stars and galaxies hosted by molecular-cooling halos form Pop~III stars. For each population, the stellar-to-halo mass ratio and the escape fraction of ionizing photons are power laws in halo mass, with amplitudes $f_{\star,10}$ and $f_{\rm esc,10}$ normalized at $10^{10}\,M_\odot$ for Pop~II and $f^{\rm III}_{\star,7}$ and $f^{\rm III}_{\rm esc,7}$ normalized at $10^{7}\,M_\odot$ for Pop~III, power-law indices $\alpha_\star$ and $\alpha^{\rm III}_\star$ for the stellar fractions and a common index $\alpha_{\rm esc}$ for the escape fractions. The X-ray emission of each population is parametrized by the soft-band luminosity per unit star-formation rate, $L_X$ and $L^{\rm III}_X$. The minimum mass of molecular-cooling halos is raised by LW radiation \citep{Machacek:2000us,Fialkov:2012su} and by the dark matter--baryon relative velocity $v_{\rm cb}$
\citep{Tseliakhovich:2010bj,Fialkov:2011iw},
\begin{equation}
\begin{split}
M_{\rm mol}^{\rm min}={}&M_0(z)\left[1+A_{\rm LW}\,J_{21}^{\beta_{\rm LW}}\right]\\
&\times\left[1+A_{v_{\rm cb}}\,\frac{v_{\rm cb}}{v_{\rm rms}}\right]^{\beta_{v_{\rm cb}}},
\end{split}
\label{eq:mmol}
\end{equation}
where $M_0(z)$ is the threshold in the absence of feedback, $J_{21}$ is the LW intensity in units of $10^{-21}\,{\rm erg\,s^{-1}\,cm^{-2}\,Hz^{-1}\,sr^{-1}}$ and $v_{\rm rms}$ is the root-mean-square relative velocity \citep{Munoz:2021psm}. We fix all astrophysical parameters to the fiducial values of EOS2021 (Table~1 of \citealt{Munoz:2021psm}). The ionization history, and hence the optical depth $\taur$, is computed self-consistently from the simulations rather than imposed.

We consider a grid of 21 MVDM models, with final masses $M=30$, 100, 300, $10^3$, $3\times10^3$, $5\times10^3$ and $10^4$\,eV and transition redshifts $z_t=10^5$, $10^6$ and $10^7$, together with a \lcdm reference simulation with identical astrophysics.
\subsection{HERA Sensitivity}
The 21~cm power spectrum is computed from the simulated lightcones in frequency bands of width 8\,MHz between 50 and 225\,MHz. We estimate the sensitivity of HERA with \texttt{21cmSense} \citep{Pober:2013jna}, assuming the complete array of 331 dishes of 14\,m diameter
\citep{DeBoer:2016tnn}, 6\,h of observation per night over one year, a receiver temperature of 100\,K and a sky temperature $T_{\rm sky}=60\,{\rm K}\,(\nu/300\,{\rm MHz})^{-2.55}$. We adopt the pessimistic foreground scenario, in which the foreground wedge extends $0.1\,h\,{\rm Mpc^{-1}}$ beyond the horizon limit and redundant baselines are combined incoherently. The uncertainty on $\Delta^2_{21}$ includes both thermal noise and cosmic variance.
\section{Results}
\label{sec:results}
\subsection{Global Signal}
\label{sec:global}
\begin{figure}[ht!]
\centering
\includegraphics[width=\columnwidth]{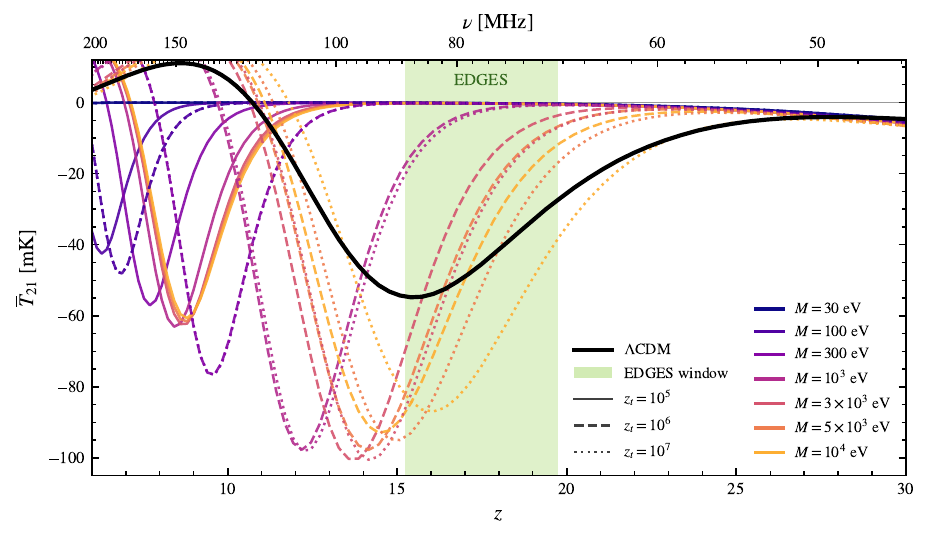}
\caption{Global 21~cm brightness temperature for all MVDM models. Colors denote the final mass $M$ and line styles the transition redshift (solid: $z_t=10^5$; dashed: $10^6$; dotted: $10^7$); the black line shows \lcdm. The upper axis gives the observed frequency. The shaded band marks the redshift range of the absorption feature reported by EDGES
\citep{Bowman:2018yin}.}
\label{fig:global}
\end{figure}

The global 21~cm signal for all models is shown in Figure~\ref{fig:global}. For comparison, the shaded band indicates the redshift range of the absorption feature reported by EDGES \citep{Bowman:2018yin}, centered at 78\,MHz with a full width of 19\,MHz ($z\simeq15.2$--$19.7$). Its reported amplitude of $\approx500$\,mK lies well outside the range spanned by our models; we note that the cosmological interpretation of this feature has been questioned \citep{Hills:2018vyr} and that it is disfavored by SARAS~3 \citep{Singh:2021mxo}. With both stellar populations, the \lcdm absorption trough reaches $-55$\,mK at $z=15.4$.

The MVDM models fall into three distinct classes. For $M\leq100$\,eV the suppression of small-scale power removes the host halos of both stellar populations over most of the simulated redshift range. For $M=30$\,eV no absorption trough forms above $z=6$, while for $M=100$\,eV a trough of depth $-42$ to $-48$\,mK appears only at $z\simeq6.3$--$6.9$. For the late transition $z_t=10^5$, all models with $M\geq300$\,eV show a trough of $-57$ to $-63$\,mK at $z\simeq7.7$--$8.8$, delayed by $\Delta z\simeq7$ with respect to \lcdm. Its depth depends only weakly on $M$, indicating that the cut-off is controlled mainly by the transition redshift. Finally, for $z_t\geq10^6$ and $M\geq10^3$\,eV the trough is between $-87$ and $-100$\,mK, almost twice as deep as in \lcdm, and narrower; it moves from $z=12.2$ for $M=10^3$\,eV to $z=16.1$ for $M=10^4$\,eV and $z_t=10^7$. The intermediate case $M=300$\,eV with $z_t\geq10^6$ reaches $-77$\,mK at $z=9.6$. For $M\leq10^3$\,eV the signals for $z_t=10^6$ and $10^7$ are nearly identical, showing that the cut-off is then set by the mass alone.

The deeper troughs arise because the suppression of the earliest and least massive star-forming halos, which host Pop~III stars and the faintest Pop~II galaxies, delays both Ly$\alpha$ coupling and X-ray heating, which in the EOS2021 model are sourced by the same galaxies. Heating is delayed more strongly than coupling, so the gas continues to cool adiabatically for longer before it is heated, and the subsequent onset of star formation is more abrupt. We note that even the heaviest, earliest-transition model ($M=10^4$\,eV, $z_t=10^7$), whose free-streaming scale lies far below the cell size, does not reproduce the \lcdm signal; we return to this point in Section~\ref{sec:conclusions}.

\subsection{Power Spectrum and Detectability}
\label{sec:ps}
\begin{figure}[ht!]
\centering
\includegraphics[width=\columnwidth]{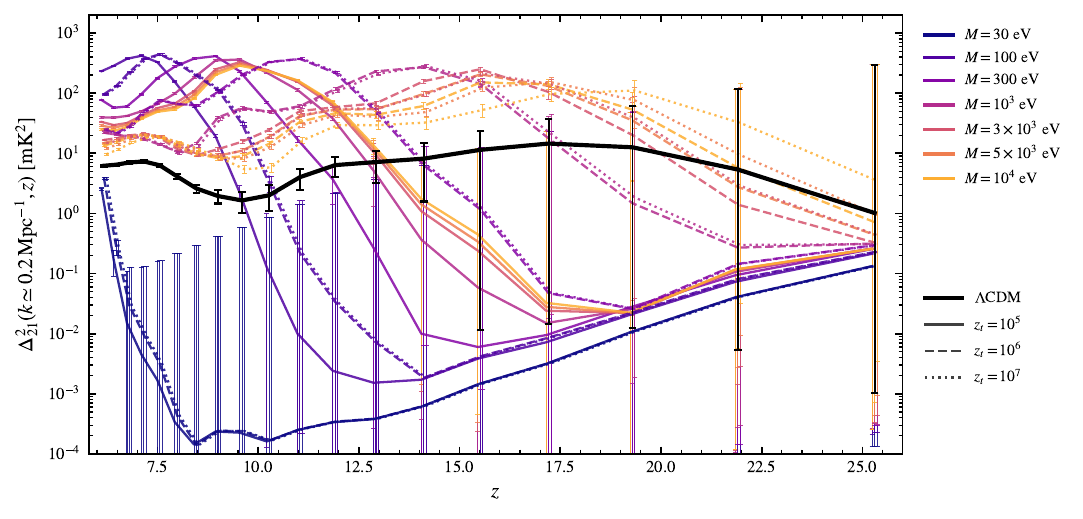}
\caption{21~cm power spectrum at $k\simeq0.2\,{\rm Mpc^{-1}}$ as a function of redshift. Colors and line styles are as in Figure~\ref{fig:global}; models with different $z_t$ are slightly offset in redshift for clarity. Error bars show the HERA thermal noise and cosmic variance for one year of observation with pessimistic foregrounds.}
\label{fig:ps}
\end{figure}

Figure~\ref{fig:ps} shows the evolution of $\Delta^2_{21}$ at $k\simeq0.2\,{\rm Mpc^{-1}}$, together with the expected HERA uncertainties. The redshift of the peak follows the same ordering as the global signal. Models with $z_t\geq10^6$ and $M\geq10^3$\,eV peak at $\Delta^2_{21}\simeq110$--$280\,{\rm mK^2}$ at $z\simeq14$--$19$, about 10--20 times the \lcdm peak of $15\,{\rm mK^2}$ at $z\simeq17$, as a result of their sharper coupling and heating transitions. For $z_t=10^5$ the same masses peak later, at $z\simeq9.6$, with $\Delta^2_{21}\simeq290$--$360\,{\rm mK^2}$. The models with $M=100$ and $300$\,eV peak at even lower redshifts ($z\simeq7.2$--$7.6$ and $9$--$11$, respectively) and reach the largest amplitudes, $\Delta^2_{21}\simeq370$--$440\,{\rm mK^2}$, because reionization proceeds very rapidly once star formation sets in, whereas $M=30$\,eV shows essentially no fluctuations. The thermal noise grows rapidly with redshift and exceeds the \lcdm signal above $z\simeq14$, so that most of the information is contained in the late stages of cosmic dawn and in the epoch of reionization. Some models are already in tension with the current HERA upper limits: at fixed astrophysics, $M=100$\,eV with $z_t\geq10^6$ gives $\Delta^2_{21}\simeq520\,{\rm mK^2}$ at $k=0.34\,h\,{\rm Mpc^{-1}}$ and $z=7.9$, above the 95\% upper limit of $457\,{\rm mK^2}$ \citep{HERA:2022wmy}, while all other models lie below the limits at $z=7.9$ and $10.4$.

We quantify the detectability of each model through the signal-to-noise ratio of its difference from \lcdm,
\begin{equation}
\left({\rm S/N}\right)^2=\sum_{z}\frac{\left[\Delta^2_{21,{\rm MVDM}}(k,z)-\Delta^2_{21,\Lambda{\rm CDM}}(k,z)\right]^2}{\sigma^2_{\rm HERA}(k,z)},
\label{eq:snr}
\end{equation}
evaluated at $k\simeq0.2\,{\rm Mpc^{-1}}$. The resulting values range from 42 for $(M,z_t)=(10^4\,{\rm eV},10^7)$ to 137 for $(30\,{\rm eV},10^5)$. They are largest for the lightest masses, whose signal differs most from \lcdm, lie between 89 and 94 for all $M\geq300$\,eV at $z_t=10^5$, and decrease with increasing mass for $z_t\geq10^6$, e.g., from 71 for $M=10^3$\,eV to 51 for $M=10^4$\,eV at $z_t=10^6$. Even for the model $(M,z_t)=(10^3\,{\rm eV},10^6)$, which is closest to \lcdm in terms of the optical depth (Section~\ref{sec:tau}), a significance of ${\rm S/N}\simeq7$ is reached after one week of observation. These values assume perfectly known astrophysics; the effect of marginalizing over astrophysical parameters is discussed in Section~\ref{sec:degeneracies}.
\subsection{Optical Depth and Ionization History}
\label{sec:tau}
\begin{figure}[ht!]
\centering
\includegraphics[width=0.85\columnwidth]{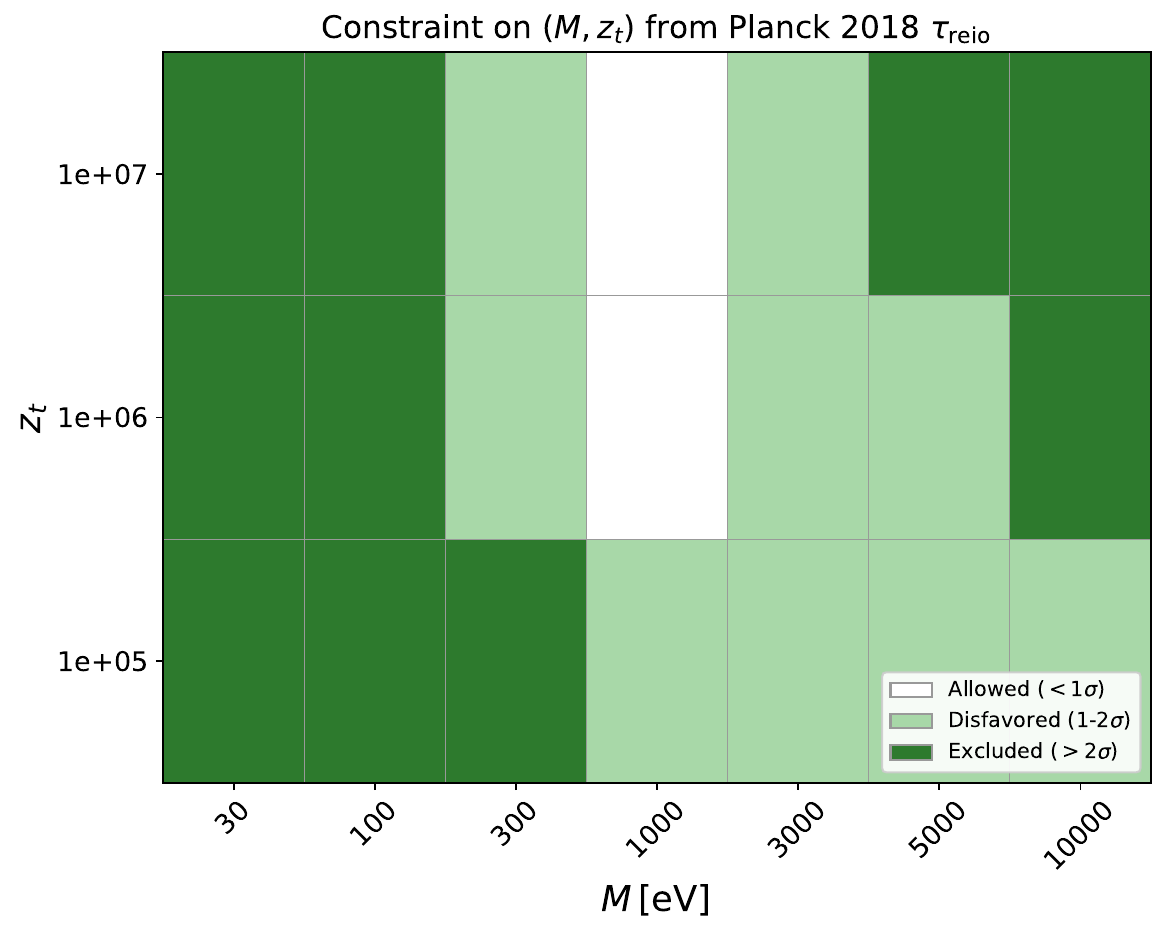}
\caption{Consistency of the MVDM models with the Planck measurement of the optical depth, $\taur=0.0544\pm0.0073$. White, light green and dark green cells correspond to deviations of $<1\sigma$, $1$--$2\sigma$ and $>2\sigma$, respectively. Astrophysical parameters are fixed to the fiducial EOS2021 values.}
\label{fig:tau}
\end{figure}

The optical depths of all models are compared with the Planck measurement, $\taur=0.0544\pm0.0073$ \citep{Planck:2018vyg}, in Figure~\ref{fig:tau}. With the additional ionizing photons from Pop~III stars, our \lcdm simulation yields $\taur=0.071$, $2.3\sigma$ above the Planck value. MVDM can shift the optical depth in either direction. In models with $M\leq100$\,eV the delay of reionization reduces it to $\taur\simeq0.038$, whereas the abrupt late star formation of the heavier models with $z_t\geq10^6$ raises it up to $0.080$. For the late transition $z_t=10^5$, $\taur$ remains between $0.039$ and $0.041$ for all $M\geq300$\,eV, i.e., $1.8$--$2.1\sigma$ below the Planck value. All models with $M\leq100$\,eV are excluded at more than $2\sigma$ for every $z_t$, as is $M=300$\,eV for $z_t=10^5$. Only $M=10^3$\,eV with $z_t=10^6$ and $10^7$ ($\taur=0.0535$ and $0.0541$) lies within $1\sigma$ of the Planck value, while the heaviest models over-ionize the IGM and are excluded at $z_t=10^7$ for $M\geq5\times10^3$\,eV ($\taur=0.072$ and $0.080$, i.e., $2.4$ and $3.6\sigma$ above Planck) and at $z_t=10^6$ for $M=10^4$\,eV ($\taur=0.070$, $2.1\sigma$).

\begin{figure*}[ht!]
\centering
\includegraphics[width=0.78\textwidth]{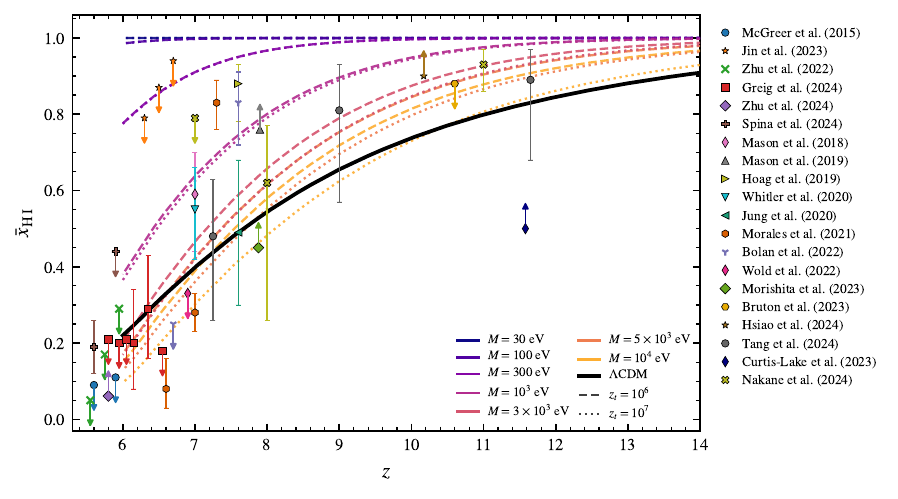}
\caption{Evolution of the volume-averaged neutral hydrogen fraction for $z_t=10^6$ (dashed) and $10^7$ (dotted), compared with \lcdm (solid black line); colors denote the final mass $M$. Symbols show observational constraints from the dark-pixel fraction in quasar spectra \citep{McGreer:2014qwa,Jin:2022jbs}, dark gaps and the associated damping wings in the Ly$\alpha$ forest \citep{Zhu:2022gap,Spina:2024uts,Zhu:2024mwh}, quasar and galaxy damping wings \citep{Greig:2024xqr,CurtisLake:2023,Hsiao:2023ezl}, and Ly$\alpha$-emitting galaxies \citep{Mason:2017eqr,Mason:2019ixe,Hoag:2019vym,Whitler:2019nul,Jung:2020lpi,Morales:2021fwv,Bolan:2021cxo,Wold:2021sjq,Morishita:2022bkr,Bruton:2023lpc,Nakane:2023cjb,Tang:2024wcj}, following the compilation of \citet{Naik:2025}. Error bars show the uncertainties quoted in the original studies (68\%, except for the 95\% upper limit of \citealt{Bruton:2023lpc}), and arrows indicate upper or lower limits. Constraints derived in redshift bins are plotted at the bin center.}
\label{fig:xhi}
\end{figure*}

These results are obtained at fixed astrophysics, and the optical depth is sensitive to the ionizing efficiency of galaxies. From the finite-difference derivatives of Appendix~\ref{app:fisher} we find ${\rm d}\taur/{\rm d}\log_{10}f_{\rm esc,10}\simeq0.035$, so that a change of only $0.2$\,dex in the Pop~II escape fraction shifts $\taur$ by about $1\sigma$. The models within $1\sigma$ should therefore be regarded as those preferred for the fiducial EOS2021 astrophysics rather than as a marginalized constraint. The exclusion of $M\leq100$\,eV is, however, robust, as these models remain almost completely neutral down to $z=7$, and no plausible increase of the ionizing efficiencies can compensate for the missing star-forming halos.

This conclusion is confirmed by the ionization histories shown in Figure~\ref{fig:xhi}, which we compare with a compilation of observational constraints \citep[following][]{Naik:2025}: upper limits from the fraction of dark pixels in the Ly$\alpha$ and Ly$\beta$ forests \citep{McGreer:2014qwa,Jin:2022jbs}, constraints from long dark gaps and the associated damping-wing absorption in the Ly$\alpha$ forest
\citep{Zhu:2022gap,Spina:2024uts,Zhu:2024mwh}, damping wings in the spectra of quasars at $z\simeq5.8$--$6.6$ \citep{Greig:2024xqr} and of galaxies at $z>10$ \citep{CurtisLake:2023,Hsiao:2023ezl}, and inferences from the Ly$\alpha$ emission of galaxies
\citep{Mason:2017eqr,Mason:2019ixe,Hoag:2019vym,Whitler:2019nul,Jung:2020lpi,Morales:2021fwv,Bolan:2021cxo,Wold:2021sjq,Morishita:2022bkr,Bruton:2023lpc,Nakane:2023cjb,Tang:2024wcj}. With Pop~III stars, reionization in \lcdm is gradual, with $\xhi=0.41$ at $z=7$, since minihalos begin to ionize the IGM early. In MVDM reionization starts later and proceeds more rapidly. For $M\leq300$\,eV the IGM is still at least 90\% neutral at $z=7$ and more than 75\% neutral at $z=6$, in conflict with essentially all constraints at $z\lesssim7$, most of which require $\xhi\lesssim0.3$ at $z\simeq5.6$--$6.6$. The models preferred by the optical depth ($M=10^3$\,eV, $z_t\geq10^6$) have $\xhi\simeq0.64$ at $z=7$ and $\simeq0.74$ at $z=7.6$, with a reionization midpoint at $z\simeq6.4$--$6.5$. These values lie within the range spanned by the Ly$\alpha$-emitter constraints at $z\simeq7$--$7.6$, which extends from $\xhi\approx0.3$ to $0.9$. At $z\gtrsim8$ the constraints indicate a largely neutral IGM, with $\xhi>0.76$ at $z\simeq8$ \citep{Mason:2019ixe}, $\xhi=0.81^{+0.12}_{-0.24}$ at $z\simeq8$--$10$ \citep{Tang:2024wcj}, $\xhi>0.9$ at $z=10.17$ \citep{Hsiao:2023ezl} and $\xhi=0.93^{+0.04}_{-0.07}$ at $z\simeq9$--$13$ \citep{Nakane:2023cjb}. These are reproduced by the $M=10^3$\,eV models ($\xhi\simeq0.8$ at $z=8$ and $\simeq0.95$ at $z=10$), whereas \lcdm and the heaviest models with $z_t=10^7$ ($\xhi\simeq0.5$ at $z=8$ and $\simeq0.75$ at $z=10$) reionize too early, in line with their high optical depths. At the low redshift end, however, the $M=10^3$\,eV models remain more neutral than the damping-wing measurements of $\xhi=0.20^{+0.14}_{-0.12}$ and $0.29^{+0.14}_{-0.13}$ at $z=6.15$ and $6.35$ \citep{Greig:2024xqr}, and in all models, including \lcdm, the neutral fraction at $z=6$, the final redshift of our simulations, exceeds the dark-pixel limits at $z\simeq5.6$--$5.9$. Reionization in our fiducial models therefore completes somewhat later than these data suggest
\citep[see also][]{Bosman:2021ovk}. Since the end of reionization depends on the assumed ionizing efficiencies (see above), this does not affect our conclusion for the lightest masses, whose neutral fraction at $z=6$ is far too high to be remedied by such adjustments.
\subsection{Astrophysical Degeneracies}
\label{sec:degeneracies}
\begin{figure*}[ht!]
\centering
\includegraphics[width=0.72\textwidth]{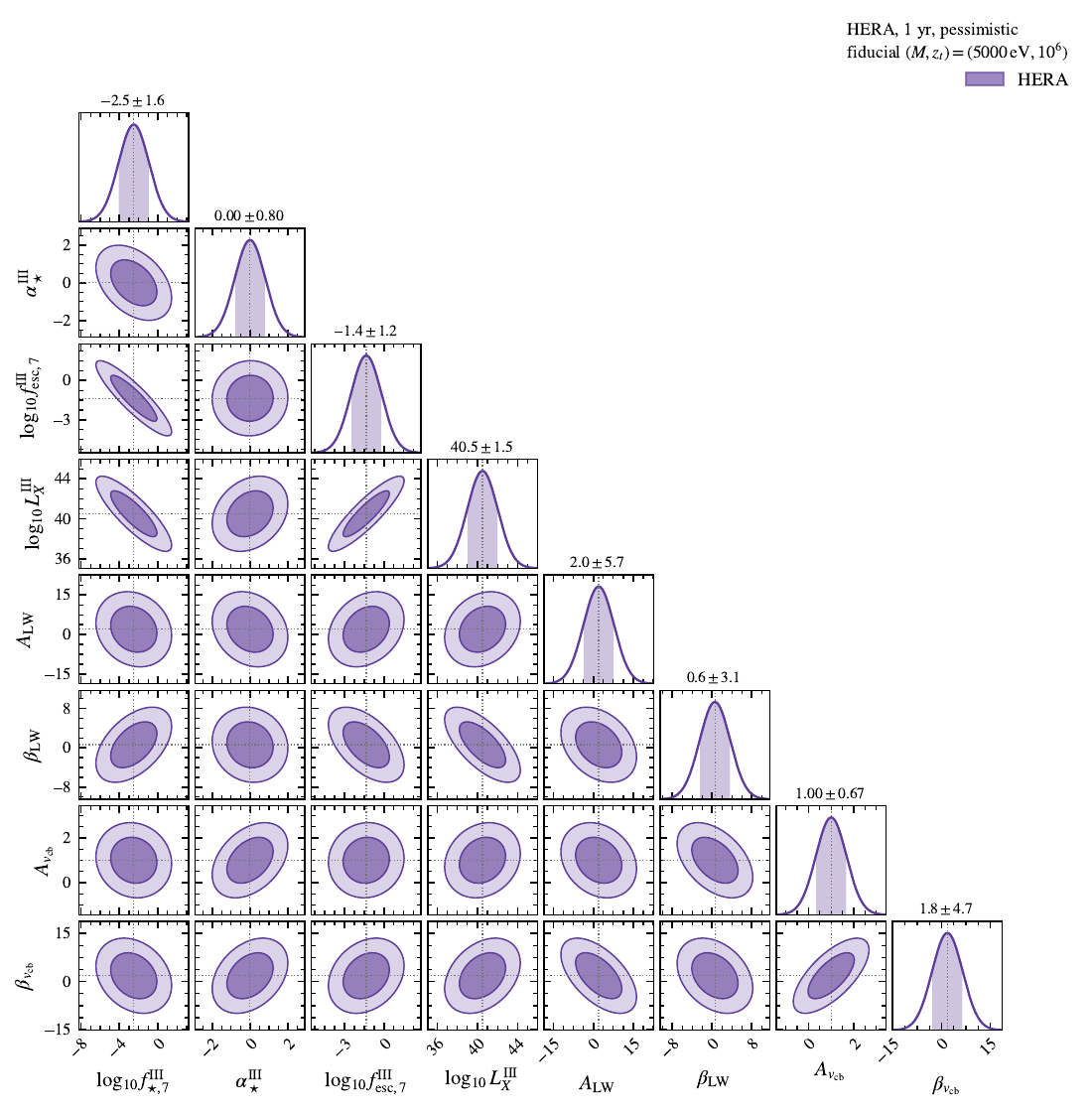}
\caption{Fisher forecast for the Pop~III and feedback parameters from one year of HERA observations at $(M,z_t)=(5\times10^3\,{\rm eV},10^6)$, marginalized over the remaining 12 parameters. Dark and light contours show the 68\% and 95\% confidence regions, dotted lines the fiducial values, and the panel titles the marginalized $1\sigma$ uncertainties.}
\label{fig:corner_popIII}
\end{figure*}

To assess how well HERA can constrain MVDM once the astrophysics is allowed to vary, we compute the Fisher matrix for 20 parameters (five cosmological, two MVDM, and 13 astrophysical) at the fiducial point $(M,z_t)=(5\times10^3\,{\rm eV},10^6)$; details are given in Appendix~\ref{app:fisher}. The forecast for the Pop~III and feedback parameters is shown in Figure~\ref{fig:corner_popIII}. The Pop~III star-formation efficiency, escape fraction, and X-ray luminosity are strongly correlated, with correlation coefficients of $-0.89$ between $f^{\rm III}_{\star,7}$ and $f^{\rm III}_{\rm esc,7}$, $+0.88$ between $f^{\rm III}_{\rm esc,7}$ and $L^{\rm III}_X$, and $-0.84$ between $f^{\rm III}_{\star,7}$ and $L^{\rm III}_X$, and their marginalized uncertainties exceed 1\,dex. The LW feedback parameters are essentially unconstrained ($\sigma_{A_{\rm LW}}\simeq5.7$, $\sigma_{\beta_{\rm LW}}\simeq3.1$), and among the feedback parameters only the streaming-velocity amplitude is measured, with $\sigma_{A_{v_{\rm cb}}}\simeq0.7$. The Pop~II parameters are better determined, with uncertainties of $0.3$--$0.45$\,dex on the star-formation efficiency, escape fraction, and X-ray luminosity (Table~\ref{tab:fisher}).

This freedom allows the astrophysics to mimic the MVDM signal. The abundance of star-forming halos is set by the MVDM cut-off, but their contribution to the signal also depends on the efficiencies of both
stellar populations; for minihalos, in addition, the minimum mass is raised by LW and streaming-velocity feedback (Equation~(\ref{eq:mmol})). As a result, marginalizing over the full astrophysical model increases the uncertainties on $\log_{10}M$ and $\log_{10}z_t$ by a factor of $\sim4$ compared with the case in which only the cosmological parameters are varied, with comparable contributions from the Pop~II and Pop~III parameters. The fully marginalized uncertainties are $\sigma(\log_{10}M)\simeq0.9$ and $\sigma(\log_{10}z_t)\simeq0.7$, with a correlation coefficient of $-0.84$ between the two, reflecting the fact that a lighter mass can be compensated by an earlier transition.

\section{Discussion and Conclusions}
\label{sec:conclusions}
We have presented the first study of the 21~cm signatures of mass-varying dark matter, including both Pop~II and Pop~III star formation together with LW and streaming-velocity feedback. The suppression of small-scale power in MVDM has a strong and qualitatively distinct effect on the signal. For $M\lesssim100$\,eV the cosmic-dawn absorption trough is essentially absent, for a late transition at $z_t=10^5$ it is delayed to $z\approx8$--$9$, and for $z_t\gtrsim10^6$ and $M\gtrsim10^3$\,eV it is nearly twice as deep as in \lcdm, at $z\simeq12$--$16$. Although the latter partly overlaps with the redshift range of the EDGES feature, its depth remains far below the reported
amplitude. With perfectly known astrophysics, one year of HERA observations would distinguish every model considered from \lcdm with ${\rm S/N}\gtrsim40$, and the models with $M=100$\,eV and
$z_t\geq10^6$ already exceed the current HERA upper limit at $z=7.9$. For the fiducial astrophysics, the Planck optical depth excludes
$M\lesssim100$\,eV at more than $2\sigma$ independently of $z_t$, and only $M\simeq10^3$\,eV with $z_t\gtrsim10^6$ agrees with Planck at $1\sigma$. The ionization history independently disfavors $M\leq300$\,eV, which
leaves the IGM largely neutral at $z\simeq6$, and favors the $M\simeq10^3$\,eV models over \lcdm at $z\gtrsim8$. However, the astrophysical parameters of both stellar populations, in particular the Pop~III efficiencies and the LW feedback, are poorly constrained by the power spectrum and are degenerate with the MVDM parameters, which limits the constraints from HERA alone to $\sigma(\log_{10}M)\simeq0.9$ and
$\sigma(\log_{10}z_t)\simeq0.7$.

Some limitations of the present analysis should be noted. First, the optical-depth constraints are derived at fixed astrophysics, and the \lcdm model itself lies $2.3\sigma$ above the Planck value for the
fiducial EOS2021 parameters; the absolute values of $\taur$, and hence the precise location of the models consistent with Planck, therefore depend on the astrophysical normalization, whereas their ordering across the parameter space is robust. Second, the heaviest models with the earliest transitions do not converge to \lcdm: for $(M,z_t)=(10^4\,{\rm eV},10^7)$ the absorption trough is $32$\,mK deeper and $\taur$ is larger by $0.009$. This suggests a residual difference in the treatment of the non-cold dark matter component, for instance in the initial density and relative-velocity fields, and part of the signal-to-noise ratio quoted for these models may arise from this difference rather than from MVDM physics. A dedicated study of the $M\to\infty$ limit is required before these models are interpreted quantitatively. Third, most of the finite-difference derivatives entering the Fisher matrix are sensitive to the adopted differencing scheme (Appendix~\ref{app:fisher}), and the forecast uncertainties should be regarded as indicative. A full likelihood analysis that varies the astrophysical parameters and combines the 21~cm power spectrum with the global signal and the optical depth will be presented in future work.

\begin{acknowledgments}
We are grateful to Amit Dutta Banik for providing the computational resources needed for this work. This work made use of the codes listed below; we thank their developers for making them public. We also acknowledge the use of Claude (Opus 5.5; Anthropic) as an AI-assisted tool during the preparation of this manuscript, including for language editing, literature searches, and assistance with code development and debugging. All scientific content, analyses, and conclusions were independently verified by the authors.  TD acknowledges the Anusandhan National Research Foundation (ANRF), Government of India, for financial support as a Research Associate through Project No. CRG/2023/003984.

The simulation outputs, analysis notebooks, and the modified \texttt{CLASS}/\cfc source code underlying this article are available from the corresponding author on reasonable request.
\end{acknowledgments}

% ...

\software{\texttt{CLASS} \citep{Blas:2011rf},
          \cfc \citep{Flitter:2023mjz,Flitter:2023xrn},
          \texttt{21cmFAST} \citep{Mesinger:2010ne},
          \texttt{21cmSense} \citep{Pober:2013jna}}

\appendix

\section{Fisher-matrix Forecast}
\label{app:fisher}
We compute the Fisher matrix
\begin{equation}
F_{ij}=\sum_{k,z}\frac{1}{\sigma^2_{\rm HERA}(k,z)}
\frac{\partial\Delta^2_{21}(k,z)}{\partial\theta_i}
\frac{\partial\Delta^2_{21}(k,z)}{\partial\theta_j}
\label{eq:fisher}
\end{equation}
at the fiducial point $(M,z_t)=(5\times10^3\,{\rm eV},10^6)$, using simulations with the same volume, resolution and initial conditions as in the main text. The sum runs over the 112 bins in $(k,z)$, out of 209 (19 frequency bands and 11 logarithmic $k$-bins between $0.015$ and $0.87\,{\rm Mpc^{-1}}$), in which the HERA noise is finite. The parameter vector $\boldsymbol{\theta}$ contains the cosmological parameters $\{h,\Omega_b,\Omega_m,A_s,n_s\}$, the MVDM parameters $\{\log_{10}M,\log_{10}z_t\}$, the Pop~II parameters $\{\log_{10}f_{\star,10},\alpha_\star,\log_{10}f_{\rm esc,10},\alpha_{\rm esc},\log_{10}L_X\}$, the Pop~III parameters
$\{\log_{10}f^{\rm III}_{\star,7},\alpha^{\rm III}_\star,\log_{10}f^{\rm III}_{\rm esc,7},\log_{10}L^{\rm III}_X\}$
and the feedback parameters $\{A_{\rm LW},\beta_{\rm LW},A_{v_{\rm cb}},\beta_{v_{\rm cb}}\}$. The optical depth is a derived quantity and is not varied independently. Derivatives are evaluated by central differences with steps of 3\% of the fiducial value for the cosmological parameters and $0.05$ for all other parameters. The Planck measurement of $\taur$ is included through an additional term $F^{\tau}_{ij}=(\partial\taur/\partial\theta_i)(\partial\taur/\partial\theta_j)/\sigma_\tau^2$, with $\sigma_\tau=0.0073$. Since the MVDM degrees of freedom are fixed by requiring $\Omega_{\rm dm}h^2=0.12$, a variation of $\Omega_m$ affects the transfer function, growth factor, and halo mass function used in the 21~cm simulation, but not the background evolution computed by
\texttt{CLASS}.

\begin{figure*}[ht!]
\begin{minipage}[t]{0.485\textwidth}
\centering
\includegraphics[width=\columnwidth]{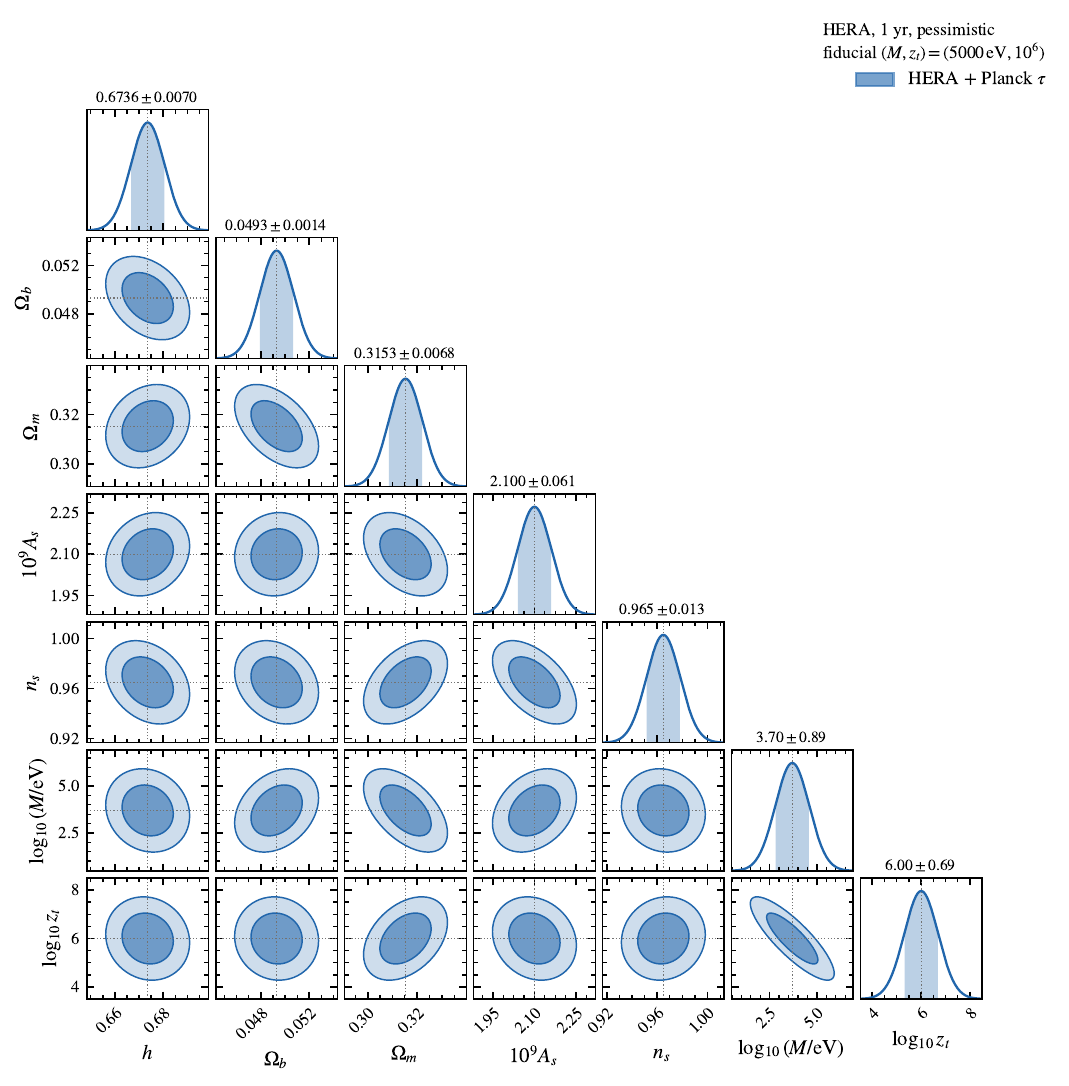}
\caption{Fisher forecast for the cosmological and MVDM parameters from HERA combined with the Planck optical depth, marginalized over all astrophysical parameters. Contours are as in Figure~\ref{fig:corner_popIII}; $A_s$ is given in units of $10^{-9}$. The contours from HERA alone differ by less than 2\%.}
\label{fig:corner_cosmo}
\end{minipage}\hfill
\begin{minipage}[t]{0.485\textwidth}
\centering
\includegraphics[width=\columnwidth]{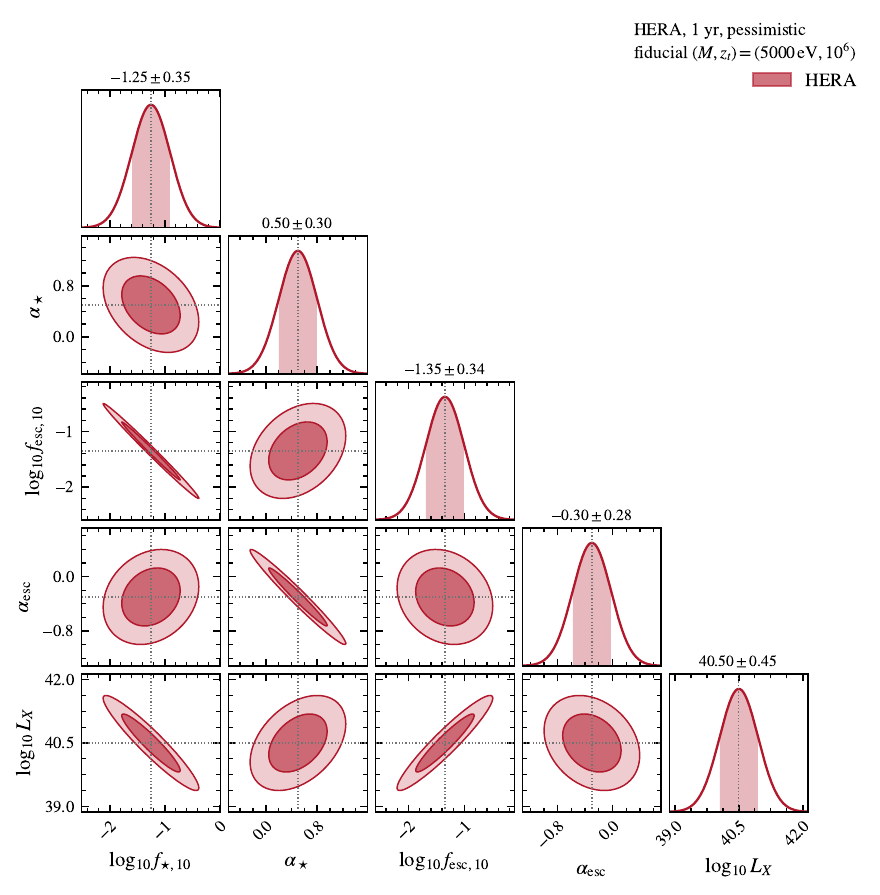}
\caption{Fisher forecast for the Pop~II parameters from HERA, marginalized over the remaining 15 parameters. Contours are as in Figure~\ref{fig:corner_popIII}.}
\label{fig:corner_popII}
\end{minipage}
\end{figure*}

The marginalized uncertainties are listed in Table~\ref{tab:fisher}, and the cosmological and Pop~II parameter blocks are shown in Figures~\ref{fig:corner_cosmo} and \ref{fig:corner_popII}. With all other parameters fixed, HERA would measure $\log_{10}M$ and $\log_{10}z_t$ with uncertainties of $0.016$ and $0.013$. When only these two parameters are varied, the uncertainties increase to $0.064$ and $0.052$, with a correlation coefficient of $-0.97$, because a lighter mass can be traded for an earlier transition at nearly fixed cut-off scale. Varying in addition the cosmological parameters gives $0.21$ and $0.19$, and adding the Pop~II parameters gives $0.48$ and $0.44$. If instead the Pop~III and feedback parameters are varied with Pop~II fixed, we obtain $0.53$ and $0.33$. Full marginalization yields $0.91$ and $0.69$. The Planck prior on $\taur$ improves these uncertainties by less than 2\%, because at this fiducial point the optical depth is more sensitive to $n_s$, $A_s$, and the escape fractions than to the MVDM parameters.

\begin{deluxetable}{lccc}
\tablecaption{Marginalized $1\sigma$ Fisher Uncertainties\label{tab:fisher}}
\tablehead{
\colhead{Parameter} & \colhead{Fiducial} & \colhead{HERA} & \colhead{HERA$+\taur$}
}
\startdata
$h$                           & 0.6736 & 0.0070 & 0.0070 \\
$\Omega_b$                    & 0.0493 & 0.0014 & 0.0014 \\
$\Omega_m$                    & 0.3153 & 0.0069 & 0.0068 \\
$10^9A_s$                     & 2.10   & 0.062  & 0.061 \\
$n_s$                         & 0.9649 & 0.013  & 0.013 \\
$\log_{10}(M/{\rm eV})$       & 3.70   & 0.91   & 0.89 \\
$\log_{10}z_t$                & 6.00   & 0.69   & 0.69 \\
\hline
$\log_{10}f_{\star,10}$       & $-1.25$ & 0.35 & 0.35 \\
$\alpha_\star$                & 0.5     & 0.30 & 0.30 \\
$\log_{10}f_{\rm esc,10}$     & $-1.35$ & 0.34 & 0.34 \\
$\alpha_{\rm esc}$            & $-0.3$  & 0.28 & 0.28 \\
$\log_{10}L_X$                & 40.5    & 0.45 & 0.45 \\
\hline
$\log_{10}f^{\rm III}_{\star,7}$   & $-2.5$  & 1.59 & 1.58 \\
$\alpha^{\rm III}_\star$           & 0.0     & 0.80 & 0.80 \\
$\log_{10}f^{\rm III}_{\rm esc,7}$ & $-1.35$ & 1.15 & 1.15 \\
$\log_{10}L^{\rm III}_X$           & 40.5    & 1.52 & 1.52 \\
$A_{\rm LW}$                       & 2.0     & 5.72 & 5.72 \\
$\beta_{\rm LW}$                   & 0.6     & 3.07 & 3.07 \\
$A_{v_{\rm cb}}$                   & 1.0     & 0.67 & 0.67 \\
$\beta_{v_{\rm cb}}$               & 1.8     & 4.70 & 4.68 
\enddata
\tablecomments{Forecast at $(M,z_t)=(5\times10^3\,{\rm eV},10^6)$ for one year of HERA observations, without and with the Planck prior on $\taur$. The three blocks list the cosmological and MVDM, Pop~II, and Pop~III and feedback parameters.}
\end{deluxetable}

To test the stability of the derivatives, we compare the forward, backward and central differences obtained from the same simulations. 
After normalization to unit diagonal, the Fisher matrix has a condition number of $4\times10^5$ and is numerically invertible. Using one-sided instead of central derivatives, we obtain fully marginalized uncertainties of $\sigma(\log_{10}M)=0.56$--$0.69$ and $\sigma(\log_{10}z_t)=0.47$--$0.58$, with correlation coefficients between $-0.73$ and $-0.84$. The qualitative conclusions, namely uncertainties of order $0.5$--$1$ on both logarithmic parameters, a strong anti-correlation between them and a degradation dominated by the astrophysical marginalization, are therefore insensitive to the differencing scheme.

\bibliography{mybib}{}
\bibliographystyle{aasjournalv7}

\end{document}